\documentclass[amsmath,amssymb,aps,prl,twocolumn,floatfix]{revtex4-2}

\usepackage{amssymb}
\usepackage{graphicx}
\usepackage{dcolumn}
\usepackage{bm}
\usepackage{amsmath}
\usepackage{mathrsfs}
\usepackage{textcomp}
\usepackage[unicode=true,bookmarks=true,bookmarksnumbered=false,bookmarksopen=false,breaklinks=false,pdfborder={0 0 1},backref=false,colorlinks=true]{hyperref}

\hypersetup{linkcolor=magenta,urlcolor=blue,citecolor=blue,pdfstartview={FitH},unicode=true}

\def\be{\begin{equation}}
\def\ee{\end{equation}}
\def\bea{\begin{eqnarray}}
\def\eea{\end{eqnarray}}

\begin{document}

\title{Observation of lattice superfluidity in the 3D attractive fermionic Hubbard model}

\author{De-Zhi Zhu$^{1,2,\ast}$}
\author{Yan-Song Zhu$^{1,2,\ast}$}
\author{Yu-Feng Song$^{1,2,\ast}$}
\author{Yu-Xuan Wang$^{1,2}$}
\author{Hao-Nan Sun$^{1,2}$}
\author{Si-Yuan Chen$^{1,2}$}
\author{Chi Zhang$^{1,2}$}
\author{Dan-Jun Zhang$^{1,2}$}
\author{Bo-Xuan Wu$^{1,2}$}
\author{Zhi-Jie Fan$^{2,3}$}
\author{Yuan-Yao He$^{5,6,3}$}
\author{Qijin Chen$^{1,2,3}$}
\author{Youjin Deng$^{1,2,3}$}
\author{Xing-Can Yao$^{1,2,3,}$}
\author{Yu-Ao Chen$^{1,2,3,4}$}
\author{Jian-Wei Pan$^{1,2,3}$}

\affiliation{$^{1}$Hefei National Research Center for Physical Sciences at the Microscale and School of Physical Sciences, University of Science and Technology of China, Hefei 230026, China}
\affiliation{$^{2}$Shanghai Research Center for Quantum Science and CAS Center for Excellence in Quantum Information and Quantum Physics, University of Science and Technology of China, Shanghai 201315, China}
\affiliation{$^{3}$Hefei National Laboratory, Hefei 230088, China}
\affiliation{$^{4}$New Cornerstone Science Laboratory, School of Emergent Technology, University of Science and Technology of China, Hefei 230026, China}
\affiliation{$^{5}$Institute of Modern Physics, Northwest University, Xi'an 710127, China}
\affiliation{$^{6}$Shaanxi Key Laboratory for Theoretical Physics Frontiers, Xi'an 710127, China}
\affiliation{$^{\ast}$These authors contributed equally to this work.}
\date{December 8, 2026}

\begin{abstract}
The attractive fermionic Hubbard model (FHM) provides a fundamental framework for pairing and superfluidity in lattice fermions~\cite{Nozieres1985,Scalettar1989,Singer1996,Chen2024}. It captures the crossover physics from Bardeen-Cooper-Schrieffer (BCS) superfluidity~\cite{SchriefferBook} to Bose-Einstein condensation (BEC)~\cite{Randeria1995} and offers insights into high-temperature superconductivity~\cite{Micnas1990,chen2005bcs}. Yet realizing and identifying this superfluid phase has long remained a central goal of the field~\cite{Hofstetter2002,Esslinger2010}, requiring ultralow temperature in a large, homogeneous fermionic Hubbard system and a probe capable of detecting superfluidity. Here we meet these requirements and present compelling evidence for lattice superfluidity in a three-dimensional (3D) attractive Hubbard system, across a broad range of interaction strengths and in both hole- and particle-doped regimes. By precisely measuring the temperature dependence of the doublon fraction, we observe a pronounced V-shaped dip at weak to intermediate interaction strengths. This dip marks the entry into a critical regime slightly above the superfluid transition, where preformed fermion pairs develop short-range phase coherence. The subsequent low-temperature evolution of the doublon fraction---a rapid rise that slows slightly near the lowest accessible temperatures---reflects the system crossing the transition and entering the superfluid phase. With increasing interaction strength, the V-shaped dip weakens progressively, revealing the BCS-BEC crossover. These observations are corroborated by determinantal quantum Monte Carlo calculations. Our results establish fermionic superfluidity on a lattice, enabling the quantum simulation of strongly correlated superconductors.
\end{abstract}

\maketitle

\section{Introduction}

A primary goal of quantum simulation is to model real solid-state materials, particularly strongly correlated superconductors. The most prominent families of unconventional superconductors are cuprates~\cite{keimer2015quantum}, iron-based compounds~\cite{Stewart2011}, and the recently discovered nickelates~\cite{Li2019}, all of which are lattice fermionic superconductors. In such systems, superfluidity is distinct from its continuum counterpart in that it often competes with other ordering tendencies, including charge- and spin-density waves and stripe phases~\cite{Fradkin2015}. The fermionic Hubbard model (FHM) is the central theoretical framework for studying this physics on a lattice~\cite{hubbard1963proc}. For example, by doping an antiferromagnetic Mott insulator, effective attractive pairing interactions are widely believed to emerge, potentially leading to d-wave superfluidity~\cite{lee2006doping,Scalapino2012}.

Ultracold fermions in optical lattices~\cite{Bloch2008} offer a clean, highly controllable quantum simulator of the FHM~\cite{Esslinger2010,Bloch2012,Ho2009a,gross2017quantum}. Over the past decade, advances in cooling lattice fermions~\cite{mazurenko2017cold,Xu2025,Chalopin2026}, realizing larger and more homogeneous systems~\cite{Shao2024,Wang2025}, and developing quantitative probes of many-body correlations~\cite{cheuk2016observation,Boll2016,Mitra2017,Chan2020} have enabled the investigation of strongly correlated phenomena that remain challenging for classical computation~\cite{arovas2022hubbard,qin2022hubbard,bohrdt2021exploration}. Recent breakthroughs include the observation of the antiferromagnetic phase transition in a 3D FHM~\cite{Shao2024} and the detection of long-range antiferromagnetic correlations in a 2D Hubbard simulator reaching the cryogenic regime~\cite{Xu2025}. However, numerical studies indicate that d-wave superfluidity would emerge only at temperatures far below current experimental reach~\cite{Xu2024,Roth2025}.

An alternative and equally important route is to realize fermionic superfluidity directly, by exploiting attractive interactions in the same Hubbard Hamiltonian. For attractive interactions ranging from weak to strong, the Hubbard model hosts a smooth crossover from Bardeen-Cooper-Schrieffer (BCS) superfluidity to Bose-Einstein condensation (BEC)~\cite{Nozieres1985}. It thus serves as a paradigmatic platform for exploring pseudogap behavior and fermionic superfluidity, directly relevant to strongly correlated superconductors~\cite{Singer1996,Chen2024}. However, despite the observation of a pseudogap signature~\cite{Brown2019} and, more recently, nonlocal fermion pairing~\cite{Hartke2023}, the central milestone of lattice fermionic superfluidity has not been reached. 

This route has proved far more difficult than reaching antiferromagnetism, owing to two main challenges. First, realizing the superfluid phase requires a sufficiently large, homogeneous Hubbard system at substantially lower temperatures. However, the attractive Hubbard system is substantially more compressible than its repulsive counterpart, making it extremely challenging to realize such a uniform, stable state with global phase coherence. Second, the standard method for detecting fermionic superfluidity---observing a condensate peak after time-of-flight expansion---fails for lattice fermions. Upon release from the lattice, the system projects into a weakly interacting normal Fermi gas, where Cooper pairs promptly dissociate, rendering their momentum distribution inaccessible.

Here we build on a large and uniform 3D lattice platform~\cite{Shao2024,Wang2025} and further push the attractive fermionic Hubbard system into the regime required for lattice superfluidity. We experimentally establish the doublon fraction $D$ as an in situ probe of this phase. At fixed filling and interaction strength, it provides a direct measure of the interaction energy per site. In BCS theory~\cite{SchriefferBook}, the condensation of Cooper pairs below $T_{\mathrm c}$ lowers the interaction energy and thus gives a positive contribution to $D$. By combining high-precision doublon detection with highly stable preparation of the Hubbard gas, we resolve distinct changes in $D$ near the superfluid transition over a range of interaction strengths $U/t$ for both hole and particle doping.

At $U/t = -5$ in the near-BCS regime, we observe a pronounced V-shaped dip in the doublon fraction near the superfluid transition. With increasing attraction, the dip remains clearly visible at $U/t = -6$ and $-8$, while weakening progressively. At $U/t = -10$, where the system approaches the BEC regime, the doublon fraction decreases monotonically across the superfluid transition without a resolvable dip. These observations are reproduced by determinantal quantum Monte Carlo (DQMC) calculations, which further reveal that pair correlations already extend over several lattice spacings at the dip and that their correlation length grows rapidly upon further cooling. This reveals that the system first enters a critical regime of strong superfluid fluctuations at the dip, slightly above $T_{\mathrm c}$, and then crosses the transition into the superfluid phase. Together, our results provide clear evidence for superfluidity in the single-band attractive Hubbard system.

\begin{figure*}[t]
	\centering
	\includegraphics[width=\textwidth]{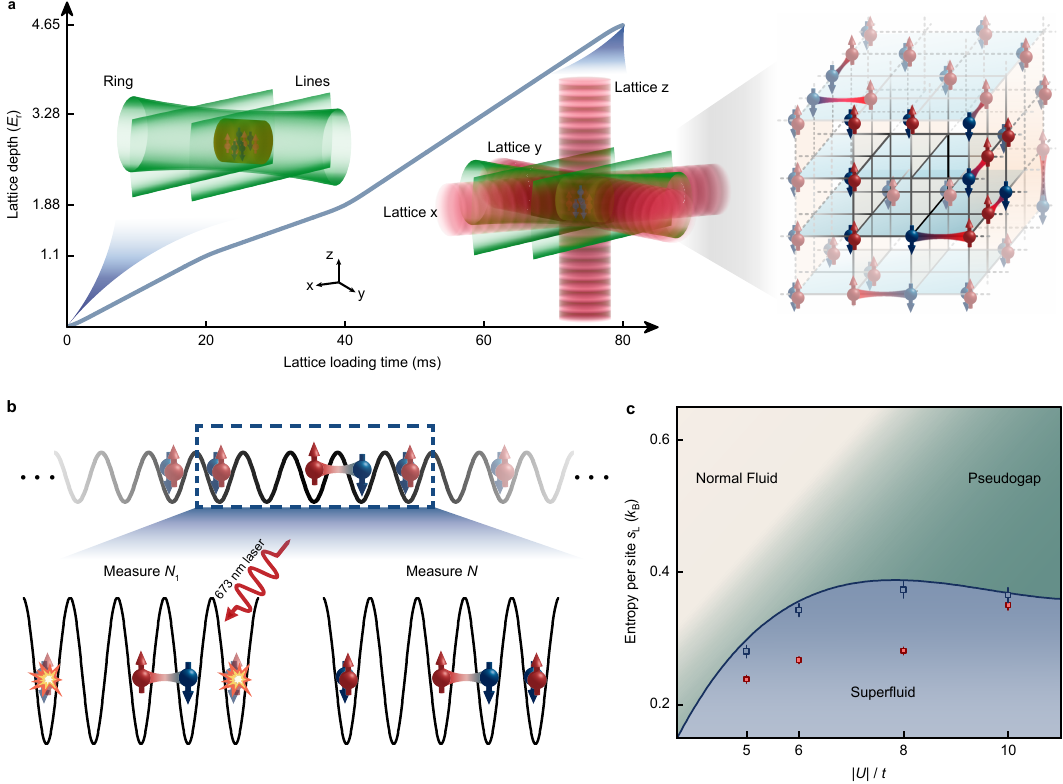}
\caption{\textbf{Experimental scheme and phase diagram.}
\textbf{a}, Preparation of the homogeneous attractive fermionic Hubbard system. A deeply degenerate Fermi gas of $^6$Li atoms is first created in a cylindrical box trap formed by a ring and two line beams. The depth of the three-dimensional flat-top optical lattice is then increased from zero to its final value over $80~\mathrm{ms}$ using a smoothed four-segment piecewise-linear ramp. The schematic illustrates the superfluid phase with both on-site and nonlocal Cooper pairing.
\textbf{b}, Doublon fraction measurement. To suppress long-term drifts, two consecutive measurements are performed for each determination of $D$. In the first measurement, atoms are pinned in a deep lattice and exposed to a $673\,\mathrm{nm}$ photoassociation pulse, after which the remaining atom number $N_1$ is measured. In the second measurement, performed under identical conditions but without the photoassociation laser, the total atom number $N$ is recorded.
\textbf{c}, Schematic phase diagram of the attractive FHM as a function of interaction strength $|U|/t$ and entropy per site $s_{\mathrm L}$. The blue solid curve denotes the DQMC calculation of the superfluid transition entropy $s_{\mathrm c}$ at an average lattice filling $n=0.90$. The red squares denote the upper bound of the lowest experimentally accessed entropy per site, $s_{\ell}$, for average fillings $n=0.83(2)$, $0.85(2)$, $0.88(2)$, and $0.95(2)$ at $U/t=-5$, $-6$, $-8$, and $-10$, respectively. The blue squares represent the superfluid transition entropy $s_{\mathrm c}$, obtained from DQMC simulations at the same fillings and interaction strengths. Error bars represent one standard error.}
	\label{fig1}
\end{figure*}

\section{Experimental scheme}

Our large and homogeneous 3D fermionic Hubbard simulator is realized by combining a cylindrical box trap~\cite{navon2021quantum,li2022second,Li2024} with a flat-top optical lattice~\cite{Wang2025}. Compared with our previous work~\cite{Shao2024}, two major advances are crucial for reaching the parameter regime required for lattice superfluidity. First, the optical quality of the hybrid trapping potentials is significantly improved. This suppresses residual spatial variations in the lattice potential and weakens boundary effects from the box trap, thereby making the Hubbard system more homogeneous. Second, the relative intensity noise of the box-trap and lattice beams is substantially reduced, by more than $10~\mathrm{dB}$ on average over the frequency range $0.8$--$25~\mathrm{kHz}$. This lowers the heating rate, allowing the Hubbard system to be prepared at lower temperatures and in many-body equilibrium.

Our system consists of a spin-balanced mixture of $^6$Li atoms in the two hyperfine states $\left|1\right\rangle \equiv \left|F=1/2, m_F=1/2\right\rangle$ ($\left|\uparrow\right\rangle$) and $\left|3\right\rangle \equiv \left|F=3/2, m_F=-3/2\right\rangle$ ($\left|\downarrow\right\rangle$). In a cylindrical box trap with diameter $53.6~\mu\mathrm{m}$ and height $54.5~\mu\mathrm{m}$, we prepare a deeply degenerate and homogeneous Fermi gas with temperature as low as $0.030(1)T_{\mathrm{F}}$ and single-particle entropy $0.158(4)k_{\mathrm{B}}$ at a density corresponding to approximately half filling in the lattice. Here $T_{\mathrm{F}}$ is the Fermi temperature and $k_{\mathrm{B}}$ is the Boltzmann constant. The achieved temperature and entropy are both more than $26\%$ lower than those in our previous work.

To prepare the Hubbard system at on-site interaction strengths from $U/t=-4$ to $-8$, we increase the lattice depth from $0$ to $4.65E_{\mathrm{r}}$ over $80~\mathrm{ms}$ using an optimized ramp profile (Fig.~\ref{fig1}a), substantially slower than the $18~\mathrm{ms}$ ramp used in our previous work. Here $E_{\mathrm{r}} = h^2/(8ma^2)$ is the recoil energy, with $h$ the Planck constant, $m$ the atomic mass, and $a = 532~\mathrm{nm}$ the lattice spacing. This markedly slower loading is enabled by the reduced heating rate and improved homogeneity, making the loading process more adiabatic. The magnetic field is set to the desired value and stabilized for $20~\mathrm{ms}$ before the optical lattice is turned on, which determines the target interaction strength. For $U/t= -10$, we instead increase the lattice depth to $5.65E_{\mathrm{r}}$ to keep the $s$-wave scattering length between the two spin states at a moderate value, which suppresses scattering-induced heating and ensures that corrections beyond the simplest single-band Hubbard description remain negligible.

At half filling, the charge $SU(2)$ symmetry of the standard attractive Hubbard model makes $s$-wave superfluid order and charge-density-wave order degenerate~\cite{Hille2020}. To lift this degeneracy and favour superfluid order, we realize hole- and particle-doped systems by preparing $5.12(6)\times10^5$ and $6.72(7)\times10^5$ atoms, respectively, in the box trap before lattice loading. Near the trap edge, the residual Gaussian tail of the box-trap potential introduces a tiny variation in the local chemical potential $\mu$, which nevertheless causes a noticeable contraction of the system for attractive interactions. The final average filling in the lattice therefore increases with  $|U|/t$. In addition, since direct thermometry in the optical lattice is challenging, we characterize the lattice temperature by an experimentally determined upper bound of the entropy per site, $s_{\mathrm L}$. At sufficiently low $s_{\mathrm L}$, both hole- and particle-doped systems enter the lattice superfluid phase, featuring on-site and nonlocal Cooper pairing, as illustrated schematically in Fig.~\ref{fig1}a.

To characterize the superfluid phase, we measure the doublon fraction $D = 2n_{\mathrm D}/n$, where $n_{\mathrm D}= \langle n_{\uparrow}n_{\downarrow}\rangle $ is the doublon density and $n= \langle n_{\uparrow}\rangle + \langle n_{\downarrow}\rangle$ is the average lattice filling. Here, a doublon denotes two atoms with opposite spins occupying the same lattice site, with $n_{\uparrow}$ and $n_{\downarrow}$ the corresponding occupation operators. Although $D$ is a local probe, it encodes key information about fermion pairing and superfluidity, and directly determines the interaction energy per site, $\varepsilon_{\mathrm{int}}=U n_{\mathrm D}=U nD/2$. To this end, we rapidly increase the lattice depth to $20E_{\mathrm{r}}$ within $20~\mu\mathrm{s}$ to freeze the hopping dynamics, followed by a $673~\mathrm{nm}$ photoassociation pulse~\cite{Liu2021} for about $8.5\tau$, where $\tau$ is the $1/e$ lifetime of doublons under illumination (Fig.~\ref{fig1}b). This selectively removes approximately $99.98\%$ of atoms on doubly occupied sites while leaving atoms on singly occupied sites essentially unaffected. The remaining atom number, denoted $N_1$, thus counts only atoms on singly occupied sites. In the immediately following experimental cycle, with the photoassociation pulse turned off and all other conditions unchanged, we measure the total atom number $N$. The doublon fraction is then obtained from $D = 1 - N_1/N$. In addition to the high-fidelity measurement of the doublon fraction, we achieve highly stable preparation of the Hubbard system. The long-term relative standard deviation of the total atom number is about $1\%$. Both are crucial for resolving the weak temperature dependence of $D$, especially the sharp dip near the superfluid transition. We further corroborate this photoassociation approach with radio-frequency spectroscopy~\cite{Wang2025} and find excellent agreement within experimental uncertainty, validating the accuracy of our doublon-fraction measurement.

\section{Experimental results and numerical simulations}

The phase diagram of the attractive FHM is sketched in Fig.~\ref{fig1}c, with the vertical axis denoting the entropy per site $s_{\mathrm L}$. The blue solid curve shows the DQMC calculations of the superfluid transition entropy $s_{\mathrm c}$ at $n=0.90$ in the thermodynamic limit, obtained by finite-size scaling of the condensate fraction. As $|U|/t$ increases, $s_{\mathrm c}$ first rises and reaches a maximum near $|U|/t\approx8$, before decreasing slowly toward the BEC regime. The blue squares show the calculated thermodynamic values of $s_{\mathrm c}$ at the experimental fillings and interaction strengths, which are slightly lower than the values at $n=0.90$. The red squares mark the upper bounds of the lowest experimentally accessed entropy per site, $s_{\ell}$. For $U/t=-5$, $-6$, and $-8$, $s_{\ell}$ lies well below $s_{\mathrm c}$, placing the system deep in the superfluid regime. For $U/t=-10$, $s_{\ell}$ remains below the transition but is closer to it, because the stronger attraction and deeper lattice reduce the adiabaticity of lattice loading.

\begin{figure*}[t]
\centering
\includegraphics[width=\textwidth]{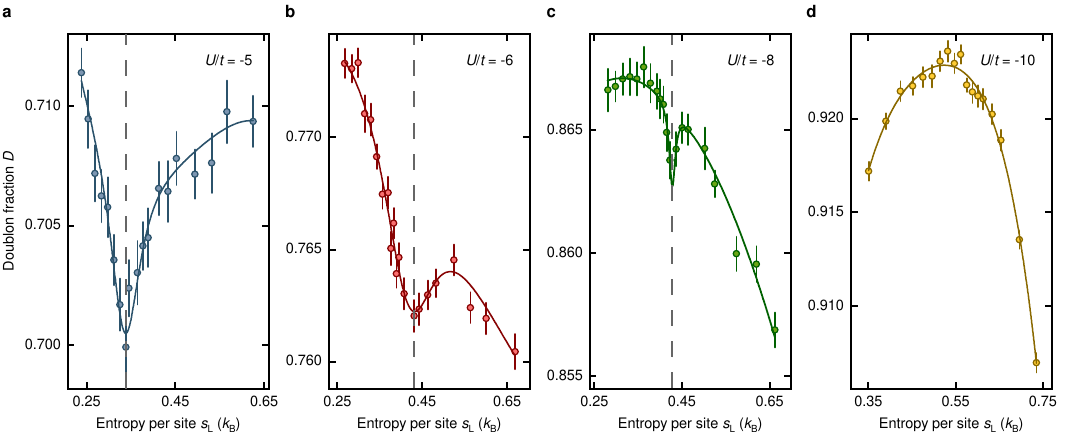}
\caption{\textbf{Doublon fraction in the hole-doped regime.} 
\textbf{a}--\textbf{d}, Experimental doublon fraction $D$ versus entropy per site $s_{\mathrm L}$ for $U/t = -5$ (\textbf{a}), $-6$ (\textbf{b}), $-8$ (\textbf{c}), and $-10$ (\textbf{d}), with average lattice fillings $n=0.83(2)$, $0.85(2)$, $0.88(2)$, and $0.95(2)$, respectively. Each data point represents the average of approximately $80$ independent measurements. Error bars denote one standard error. Solid lines are empirical fits with a linear combination of a polynomial and a Lorentzian function, shown as guides to the eye. The vertical dashed lines mark the fitted experimental dip entropy $s_{\mathrm{dip}}$.}
\label{fig2}
\end{figure*}

We begin with $U/t=-5$, where the system lies in the near-BCS regime of the BCS-BEC crossover. As shown in Fig.~\ref{fig2}a, the measured doublon fraction $D$ exhibits a pronounced V-shaped dependence on the entropy per site $s_{\mathrm L}$. The doublon fraction decreases smoothly as $s_{\mathrm L}$ is decreased from about $0.5k_{\mathrm B}$ and reaches a minimum at entropy per site $s_{\mathrm{dip}}$. As found in theoretical studies of the attractive FHM~\cite{Singer1996,Keller1999,Keller2001,Peters2015}, as well as in our weak-coupling calculation, $D$ has a nonmonotonic temperature dependence in the normal state, with a broad maximum near the highest entropy probed in our measurements. On the higher-entropy side, cooling suppresses thermal fluctuations and allows the attractive interaction to enhance local doublon formation. Upon further cooling, coherent hopping becomes increasingly important. The associated second-order processes, characterized by the exchange energy $J=4t^2/|U|$, involve virtual tunnelling of atoms in a doublon to neighbouring sites. This reduces the weight of double occupancy, and hence $D$ decreases.

As the entropy is lowered further, however, the measured $D$ turns sharply upward, with the rise slowing slightly at the lowest entropies. In the weak-interaction regime, BCS mean-field theory~\cite{SchriefferBook} predicts that below $T_{\mathrm c}$, Cooper pairs condense into a coherent superfluid state, establishing a finite off-diagonal long-range order parameter $\Delta_{\mathrm{sf}} > 0$. The nonzero anomalous average $\langle c_{i\downarrow}c_{i\uparrow}\rangle$ enhances the probability of finding two fermions with opposite spins on the same site. This gives a positive superfluid contribution to the doublon fraction, $D^{\mathrm{sf}}\approx\frac{2\Delta_{\mathrm{sf}}^2}{nU^2}$, whose growth can abruptly reverse the gradual decrease of the normal-state background. This picture is also supported by our weak-coupling calculation at $U/t=-2$, where the sharp rise in $D$ below $T_{\mathrm c}$ arises from the rapid growth of the Cooper-pair condensate and serves as a hallmark of the superfluid transition. 

In the BCS-BEC crossover, however, Cooper pairs can form before they condense~\cite{Singer1996,Keller2001,Sewer2002}. In the critical regime just above $T_{\mathrm c}$, correlations between these preformed pairs extend over increasing distances on cooling, and short-range phase coherence develops between them. This critical enhancement of pair correlations can lower the interaction energy, giving a positive contribution to $D$ for $U<0$. When this increase outweighs the decrease of the normal-state background, the declining trend in $D$ is reversed. The dip is therefore expected to occur slightly above $T_{\mathrm c}$.

The V-shaped feature in $D$ becomes progressively weaker with increasing attraction. It remains pronounced for $U/t=-6$ and is shallower but still sharp for $U/t=-8$, where the lowest-entropy data flatten. For $U/t=-10$, no resolvable dip is observed: after passing through a broad maximum, $D$ decreases smoothly over the measured entropy range. This evolution reflects the crossover from spatially extended Cooper pairs to tightly bound on-site pairs. As $|U|/t$ increases, the characteristic temperature for pair formation, $T^*$, lies increasingly far above $T_{\mathrm c}$~\cite{Nozieres1985,SadeMelo1993}. A normal state with pseudogap-like characteristics is then expected above $T_{\mathrm c}$, in which pair formation raises the overall level of $D$ over a broad temperature range below $T^*$~\cite{Singer1996,Keller2001,Sewer2002}. As these preformed pairs become more tightly bound, the virtual tunnelling that drives the normal-state decrease in $D$ weakens. Moreover, these pairs are already predominantly on-site above $T_{\mathrm c}$, so the development of phase coherence among them has less effect on double occupancy, leading to a smaller rise in $D$ at low temperatures. Therefore, the V-shaped dip becomes shallower towards the BEC regime and eventually disappears when the increase in $D$ due to pair coherence is too small to reverse the normal-state decrease.

 \begin{figure*}[t]
\centering
\includegraphics[width=\textwidth]{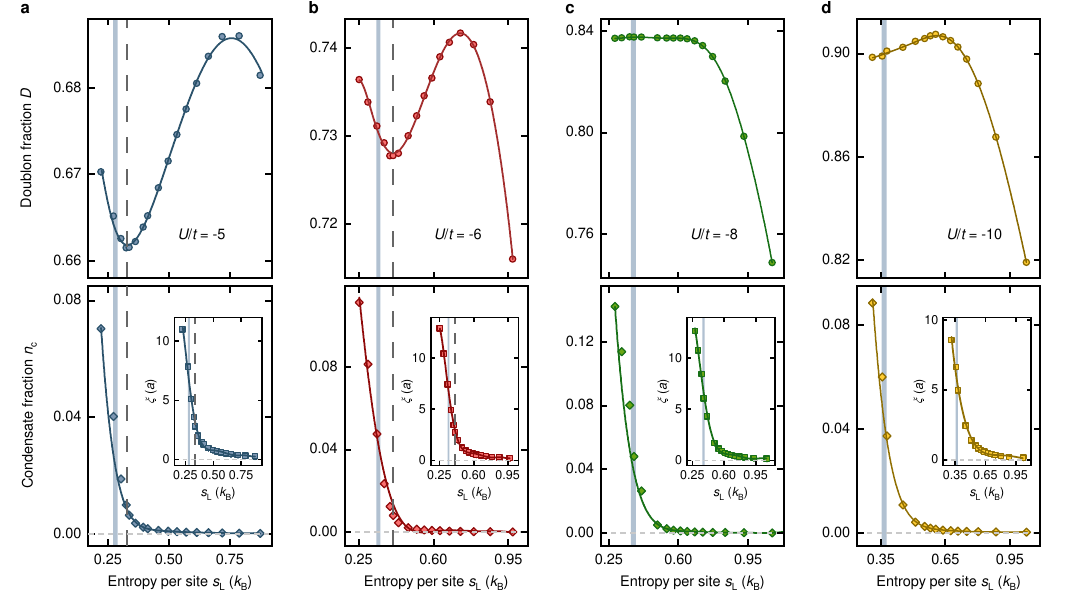}
\caption{\textbf{Numerical doublon fraction and condensate fraction.}
  \textbf{a}--\textbf{d}, 
 Doublon fraction $D$ (top panels) and condensate fraction $n_{\mathrm c}$ (bottom panels) for a lattice of linear size $L=12$ as a function of entropy per site $s_{\mathrm L}$, at $U/t=-5$, $-6$, $-8$, and $-10$, with corresponding average fillings $ n = 0.83$, $0.85$, $0.88$ and $0.95$, respectively. The inset in each bottom panel shows the pair correlation length $\xi$ versus entropy per site $s_{\mathrm{L}}$. Error bars represent one standard error and are smaller than the symbols, where they are not visible. Solid lines are empirical fits using a polynomial plus a Lorentzian (top panels) and a polynomial (bottom panels and insets), shown as guides to the eye. The dashed vertical lines in \textbf{a} and \textbf{b} mark the fitted dip entropies $s_{\mathrm{dip}}$ obtained from the DQMC curves. The blue bands mark the superfluid transition entropy $s_{\mathrm c}$ in the thermodynamic limit, with their widths indicating the $1\sigma$ confidence intervals.
}
\label{fig3}
\end{figure*}

Our experimental observations are further corroborated by DQMC calculations performed at the experimental fillings and interaction strengths on an $L\times L\times L$ lattice with $L=12$. The upper row of Fig.~\ref{fig3} shows the calculated doublon fraction $D(s_{\mathrm L})$. For $U/t=-5$ and $-6$, the calculated $D(s_{\mathrm L})$ reproduces the experimentally observed dip feature. The dips occur at entropies $s_{\mathrm{dip}}$ (dashed lines) slightly above the critical entropies $s_{\mathrm c}$ in the thermodynamic limit (blue bands). While the numerical dips are smoother and broader than those in the experiment, their positions closely align with the experimental dip positions. In units of $k_{\mathrm B}$, the experimental values are $s_{\mathrm{dip}}=0.338(3)$ and $0.432(6)$ for $U/t=-5$ and $-6$, compared with the corresponding DQMC values $0.330(2)$ and $0.412(3)$, respectively. At $U/t=-8$, the DQMC curve flattens at low entropy without showing a resolved dip, whereas the experiment reveals a small but sharp dip at $s_{\mathrm{dip}}=0.428(2)$ (Fig.~\ref{fig2}c). For $U/t=-10$, the DQMC result confirms the experimentally observed smooth decrease of $D$ at low entropy. 

Our DQMC calculations also show a $\lambda$-like anomaly in the specific heat, which rises sharply near the dip temperature and peaks near $T_{\mathrm c}$. For weak to intermediate attractions ($|U|/t<8$), the peak originates mainly from the interaction-energy derivative $\partial\varepsilon_{\mathrm{int}}/\partial T$. Experimentally, we extract this derivative from the measured $D$ using temperatures calibrated via the calculated $s_{\mathrm L}(T)$ curve. We find a clear peak near $T_{\mathrm c}$, which is consistent with the system crossing the transition into the superfluid phase. 

While the qualitative features of $D(s_{\mathrm L})$ are well reproduced by DQMC, the calculated absolute values of $D$ are systematically lower than the experimental values. This offset may partly arise from residual spatial variations of the chemical potential in our experimental system. We examine their effects at $U/t=-5$, a representative case with a well-resolved dip in both experiment and DQMC. Including these variations raises the calculated values of $D$, bringing them closer to experiment. Crucially, the characteristic dip persists at nearly the same entropy, and $s_{\mathrm c}$ remains unchanged within uncertainty. This demonstrates that the superfluid phase is robust against the residual chemical-potential variations in our experiment.

To investigate how pair correlations evolve near the dip in $D$, we calculate the condensate fraction $n_{\mathrm c}$ and the real-space pair correlation function $P(r)$. The extracted correlation length $\xi$ reaches several lattice spacings at $s_{\mathrm{dip}}$ and grows steeply upon further cooling (see Fig.~\ref{fig3}a,b, insets). Because $\xi$ becomes comparable to the finite size $L=12$, a nonzero $n_{\mathrm c}$ appears even before the entropy reaches $s_{\mathrm{dip}}$ (see Fig.~\ref{fig3}a,b, lower panels), whereas true long-range order---and thus finite $n_{\mathrm c}$ in the thermodynamic limit---emerges only at $s_{\mathrm c}$. The lower panels of Fig.~\ref{fig3}a--d further show $n_{\mathrm c}$ rising rapidly as the entropy approaches $s_{\mathrm c}$ from above. These results indicate that the dip marks entry into the critical regime of strong superfluid fluctuations just above $T_{\mathrm c}$. 

Fluctuations of the superfluid order parameter are generally expected to smear the dip in this critical regime. It is therefore striking that, whenever the dip is experimentally visible, it retains a sharp V shape. While our finite-size analysis suggests that increasing $L$ does sharpen the dip without appreciably shifting its position, it remains unclear whether DQMC simulations on even larger lattices would fully reproduce the experimentally observed sharpness. In addition, long-wavelength residual variations of the chemical potential and boundary effects of the box trap could also influence the shape of the measured dip. Capturing both effects on experimental length scales is beyond the reach of current DQMC calculations. The persistence of this sharpness with increasing attraction stands out as an unexpected experimental finding whose microscopic origin warrants further investigation.

\begin{figure*}[t]
\centering
\includegraphics[width=\textwidth]{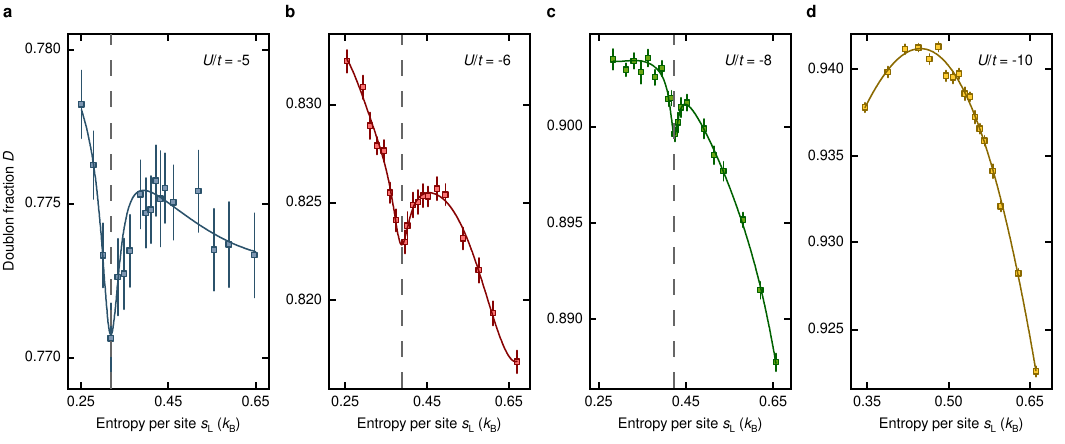}
\caption{\textbf{Doublon fraction in the particle-doped regime.} 
\textbf{a}--\textbf{d}, Doublon fraction $D$ versus entropy per site $s_{\mathrm L}$ measured at four interaction strengths, $U/t = -5$ (\textbf{a}), $-6$ (\textbf{b}), $-8$ (\textbf{c}), and $-10$ (\textbf{d}), with corresponding average lattice fillings $n = 1.04(2)$, $1.05(2)$, $1.09(2)$, and $1.15(2)$, respectively. Each data point is obtained from the average of approximately $80$ independent measurements, with the error bar showing the corresponding standard error. Solid lines are empirical fits with a linear combination of a polynomial and a Lorentzian function, shown as guides to the eye. The vertical dashed lines mark the fitted experimental dip entropy $s_{\mathrm{dip}}$.}
\label{fig4}
\end{figure*}

To investigate lattice superfluidity in the particle-doped regime as well, we carry out measurements of $D(s_{\mathrm L})$ for $n>1$ across the BCS-BEC crossover. According to particle-hole symmetry of the attractive Hubbard model, the doublon fractions on the two sides of half filling are related by $D(n)=2-\frac{2}{n}+\frac{2-n}{n}D(2-n)$, providing a natural benchmark for comparing the hole- and particle-doped measurements. As shown in Fig.~\ref{fig4}, the data for $n>1$ display the same characteristic features as those for $n<1$. A pronounced V-shaped feature is observed at $U/t=-5$ and $-6$. It weakens but remains discernible at $U/t=-8$, whereas at $U/t=-10$, no dip is resolved and $D$ decreases smoothly across the superfluid transition. The extracted $s_{\mathrm{dip}}$ and $s_\ell$ values follow the same interaction dependence as on the hole-doped side. At $U/t=-8$, where the two fillings are approximately symmetric about half filling, we obtain $s_{\mathrm{dip}}=0.424(2)k_{\mathrm B}$ at $n=1.09(2)$, in good agreement with $s_{\mathrm{dip}}=0.428(2)k_{\mathrm B}$ at $n=0.88(2)$. The corresponding doublon fractions are also consistent with particle-hole symmetry. Using $D=0.8638(7)$ at $n = 0.88(2)$, the relation predicts $D \approx 0.893$ at the conjugate filling $n \approx 1.12$, close to the measured value $D = 0.8996(4)$. Together, these results establish lattice superfluidity and the BCS-BEC crossover in both doping regimes.

\section{Outlook}

We have realized and characterized fermionic lattice superfluidity in the three-dimensional attractive FHM across the BCS-BEC crossover, in both hole- and particle-doped regimes, through high-precision measurements of the temperature dependence of the doublon fraction. At weak to intermediate interaction strengths, the doublon fraction exhibits a characteristic V-shaped dip as the system cools from the normal state into the critical regime, where preformed pairs develop short-range phase coherence, and then crosses the transition into the superfluid phase. An important next step is to understand how superfluid coherence emerges from a pseudogapped normal state~\cite{chen2005bcs}, and how this depends on doping and interaction strength. One possible approach is to investigate why the observed dip in $D(s_{\mathrm L})$ is so sharp in the presence of critical fluctuations. Another key direction is to investigate how genuine lattice effects fundamentally reshape the superfluid state itself, including its collective excitations, transport properties, and vortex physics. Furthermore, we are now in a position to explore how this lattice superfluid evolves under spin imbalance, where Fermi surface mismatch may drive pairing at finite momentum and give rise to a spatially modulated superfluid of the Larkin-Ovchinnikov type~\cite{Larkin1965,Kinnunen2018}. More broadly, the techniques developed and physical insights gained through these studies will pave the way for realizing and understanding the highly anticipated $d$-wave superfluidity in the repulsive FHM.

\begin{acknowledgments}
We thank G. Roati for discussions. This work is supported by the Quantum Science and Technology-National Science and Technology Major Project (grant no. 2021ZD0301900), NSFC of China (grants no. 12625421 and no. 92476001), the Chinese Academy of Sciences (CAS), the Anhui Initiative in Quantum Information Technologies, the Shanghai Municipal Science and Technology Major Project (grant no. 2019SHZDZX01), the Basic Science Center Project of NSFC (grant no. 12488301), and the New Cornerstone Science Foundation.
\end{acknowledgments}

\end{document}